# A Versatile Peroxiredoxin Backbone for Protein Scaffolding

**Authors:**

Alexis Boutilliat [1], Mateo Sarica [2], Benoit Bragantini [2], Hortense Mazon [2], Sophie Rahuel-Clermont [2], Julie Couillaud [1], Louis Bézert [1], Marie-Eve Chagot [2,*], Alexandre Kriznik [2,*], Marc Quinternet [2,*]

**Affiliations**:

1. CATSALYZE, Biopôle de la faculté de médecine, Av. de la Forêt de Haye, 54500 Vandœuvre-lès-Nancy
2. Université de Lorraine, CNRS, IMoPA, UMR7365, F-54000 Nancy, France.

**Corresponding authors**:

Marie-Eve Chagot:

mailing address: Biopôle de la faculté de médecine, Av. de la Forêt de Haye, 54500 Vandœuvre-lès-Nancy, France ; tel : +33 372 746 632 ; email : marie-eve.chagot@univ-lorraine.fr

Alexandre Kriznik:

mailing address: Biopôle de la faculté de médecine, Av. de la Forêt de Haye, 54500 Vandœuvre-lès-Nancy, France ; tel : +33 372 746 556 ; email : alexandre.kriznik@univ-lorraine.fr

Marc Quinternet.

mailing address: Biopôle de la faculté de médecine, Av. de la Forêt de Haye, 54500 Vandœuvre-lès-Nancy, France ; tel : +33 372 746 664 ; email : marc.quinternet@univ-lorraine.fr

**Running title**:

Peroxiredoxins are efficient protein scaffolds

**List of total number of manuscript pages, supplementary material pages, tables, and figures**:

manuscript pages: 21

supplementary material pages: 3

tables: 0

figures: 4

## **Description of supplementary material**:

Supplementary figure S1. Protein sequences used in this study.

Supplementary figure S2: Functional characterization of pfuPrxM in a carbonic anhydrase activity assay.

Supplementary figure S3: In vitro characterization of the decameric ring architecture of the pfuPrxM S77C variant.

## ABSTRACT

Protein engineering has emerged as a pivotal tool in biotechnology, enabling the design of tailored processes exploiting enhanced protein functions, stability, and efficiency across diverse sectors such as pharmaceuticals, agriculture, and environmental sustainability. Among the various possibilities available to developers, immobilization of active proteins appears as a crucial strategy for enhancing stability, reusability, and functional efficiency. Here, we studied the structural and biophysical features of a non-catalytic variant of the peroxiredoxin from *Pyrococcus furiosus* (pfuPrxM) that forms a thermostable decameric ring. We showed that, by carrying multiple copies of a carbonic anhydrase, this ring could significantly improve the purification yield and the efficiency of the linked enzyme. In addition to the modular assembly possibilities offered by the pfuPrxM decamer, we also designed a Serine to Cysteine mutation that further enhances the thermal stability of the ring itself by forming a disulfide bridge between two monomers of pfuPrxM. In this work, we show that peroxiredoxins could serve as versatile scaffolds in protein engineering and biocatalysis and provide foundations for the development of a customizable nanostructured tool for biotechnology.

## ABBREVIATIONS

Prx, Peroxiredoxin

pfuPrxM, catalytically inactive mutant of Prx from *Pyrococcus furiosus*

CA, Carbonic Anhydrase

LC-MS, reverse-phase chromatography coupled to mass spectrometry

Cryo-EM, Cryo-Electron Microscopy

DLS, Dynamic Light Scattering

ITC, Isothermal Titration Calorimetry

DSC, Differential Scanning Calorimetry

Tm, Midpoint denaturation temperature

CTC, Critical Transition Concentration

WAU, Wilbur-Anderson Units

CRD, Carbohydrate Recognition Domain

SDS-PAGE, Sodium Dodecyl Sulfate PolyAcrylamide Gel Electrophoresis

TCEP, Tris(2-carboxyethyl)phosphine hydrochloride

HEPES, 4-(2-hydroxyethyl)-1-piperazineethanesulfonic acid

pI, Isoelectric Point

RMSD, Root Mean Square Deviation

IPTG, isopropyl β-D-1-thiogalactopyranoside

# INTRODUCTION

Enzyme immobilization on solid supports has emerged as a pivotal technique in biotechnology. It is widely used to improve enzyme stability, reusability, and integration into biotechnological processes. Since the pioneering work of Axén and colleagues on Sepharose matrices [1], numerous immobilization strategies, including adsorption, covalent attachment, entrapment, and encapsulation, have been developed, each offering distinct advantages and limitations. While immobilization can enhance enzyme robustness and facilitate catalyst recovery, it may also alter protein structure, dynamics, and catalytic activity [2,3]. Advances in support materials, particularly nanostructured and functionalized surfaces, have further expanded applications in industrial biocatalysis, biosensing, and biomedical technologies [4]. However, optimizing enzyme-support interactions still requires a detailed molecular understanding of the structural determinants governing immobilization and activity.

An alternative strategy to conventional immobilization relies on protein engineering to genetically encode the spatial organization of enzymes. Among these approaches, fusion proteins have emerged as powerful tools for combining multiple functionalities within a single polypeptide chain. By genetically linking two or more protein domains, fusion proteins can improve enzyme stability, solubility, purification, and catalytic performance while preserving homogeneous reaction conditions. Fusion of multiple catalytic domains has also enabled the construction of multifunctional enzymes that promote substrate channeling and increase the efficiency of cascade reactions [5].

Beyond the optimization of individual enzymes, fusion-based strategies have recently been extended to the development of protein scaffolds that organize enzymes through specific protein-protein interactions rather than attachment to synthetic materials. Inspired by natural multienzyme assemblies such as cellulosomes and metabolons, these scaffolds increase the local concentration of enzymes while preserving their mobility and catalytic accessibility [6,7]. Recent advances in protein engineering have further expanded these strategies through the rational design of self-assembling protein architectures and modular systems enabling the controlled organization of multiple functional proteins [8,9]. These approaches include engineered protein-protein interfaces, covalent coupling systems such as SpyTag/SpyCatcher, and protein building blocks based on tetratricopeptide repeat domains. In particular, recent work has demonstrated the potential of engineered CTPR-based scaffolds to organize enzymes through reversible disulfide-mediated or metal-driven interactions [10].

In this context, oligomeric proteins with highly ordered and repetitive architectures represent particularly attractive scaffold candidates, as they provide multiple anchoring sites within a defined structural framework. Such genetically encoded scaffolds offer the possibility of combining the benefits of immobilization with the structural precision and flexibility of soluble protein assemblies.

Peroxiredoxins (Prxs) are a ubiquitous family of thiol-based peroxidases that play a crucial role in cellular redox homeostasis by catalyzing the reduction of hydrogen peroxide ($H_2O_2$), peroxynitrite, and organic hydroperoxides [11,12]. Beyond enzymatic activity, structural transitions in Prxs play a role in redox signaling. Under oxidative stress, the hyperoxidation of the peroxidatic cysteine to sulfinic acid can trigger conformational changes and stabilization that modulate protein-protein interactions and cellular responses [13,14]. These properties allow Prxs to act as redox sensors and regulators of pathways involved in cell proliferation, apoptosis, and inflammation [11]. Given their structural versatility and functional importance, Prxs are increasingly studied as potential therapeutic targets and biomarkers for oxidative stress-related diseases, including cancer, neurodegenerative disorders, and inflammatory conditions [15].

Prxs are categorized into six families, according to the active-site structure and sequence classification [16]. They operate by three major mechanisms (typical 2-Cys, atypical 2-Cys, and 1-Cys) based on the number and position of conserved cysteine residues involved in their catalytic cycle [17]. Their three-dimensional structure is critical for their function, influencing both catalytic efficiency and regulatory roles [12,16]. Structurally, they share a conserved thioredoxin fold composed of a central five- to seven-stranded β-sheet surrounded by α-helices, which provides a stable framework for enzymatic activity.

A key feature of Prxs from most families is their ability to form homodimers and higher-order oligomers, such as decamers or dodecamers, through domain-swapping interactions and interface stabilization [18]. Except for the BCP family, the minimal functional unit is a homodimer. In the case of Prx1 and Prx6 families, the Prx active unit is a symmetrical head-to-tail dimer stabilized by interactions between two β-strands that define interface B. Their assembly can be seen as an association of homodimers defining a dimer-dimer interface named A, into pentagonal or hexagonal rings. Mostly, a pentagonal decamer made of five homodimer is found. The oligomeric state is dynamic and can shift between low-molecular-weight (dimeric) and high-molecular-weight (decameric or higher) assemblies, depending on redox conditions and cellular signaling [18,19]. This structural plasticity is essential for their dual function as peroxidases and chaperones. The active site contains a peroxidatic cysteine residue that reacts with peroxide substrates, forming a sulfenic acid intermediate. In Prxs acting as typical 2-Cys from the Prx1 family, a resolving cysteine from the neighboring monomer within the dimer forms a disulfide bond with the sulfenic acid, which is then reduced by thioredoxin or other reductants [17,19].

Inspired by the structural versatility and self-assembling properties of Prxs, we envisioned using the Prx decameric ring as a protein-based scaffold for enzyme organization. The ability of Prxs to form stable, symmetric oligomeric structures, particularly pentameric rings of homodimers, offers a great opportunity to spatially expose catalytic domains. Using multiple approaches, we deeply describe the biophysical properties of a cysteine-less mutant of the Prx from *Pyrococcus furiosus* (pfuPrxM) and its use as an efficient scaffold for a carbonic anhydrase. We also developed a variant that improves the thermostability of pfuPrxM.

## RESULTS

### *An inactive mutant of Peroxiredoxin from Pyrococcus furiosus forms a thermostable decameric ring.*

Designing robust protein scaffolds requires overcoming the inherent structural fragility of the protein backbone itself, especially when they are used to host functional domains. To sidestep these limitations, we turned to extremophilic organisms, specifically Archaea, as a source of naturally resilient structures. These microorganisms thrive in high temperatures, extreme pH, and salinity, and their proteins have evolved to remain functional under such harsh conditions. We focused on a Prx6 family peroxiredoxin from *Pyrococcus furiosus* (pfuPrx), a hyperthermophile that grows optimally near 100 °C. The wild-type protein (UniProt Q8U218) contains two catalytic cysteines, the peroxidatic Cys46 and the resolving Cys211, as well as an additional Cys205. To inactivate its enzymatic function and prevent redox-driven reactions and conformational changes, we mutated all cysteines to serines, generating a catalytically inert variant, pfuPrxM (Figure S1).

The hexahistidine-tagged (his-) mutant protein was expressed in *Escherichia coli* and purified in high yield (~100 mg or 3.6 µmol of monomer /Liter of culture, considering the monomer; Figure 1A), making it suitable for use as a scaffold. To determine whether pfuPrxM retained its native oligomeric state, we performed size-exclusion chromatography coupled to native mass spectrometry (SEC-nMS) at a decamer concentration of 10 µM, which revealed one charge-state distribution (35+ to 38+) corresponding to a species of 273.9 kDa (Figure 1B), consistent with a decameric assembly. Cryo-EM imaging performed at equivalent concentration confirmed that the visible particles adopt predominantly a ring-shaped architecture, with an average diameter of approximately 13 nm (Figure 1C). Dynamic light scattering measured at a monomer concentration of 50 µM supported these observations, yielding a hydrodynamic diameter of 11.8 $\pm$ 2.2 nm combined with a low polydispersity index of 8.3 % (Figure 1D). Thus, despite the Cys/Ser mutations, pfuPrxM maintains the characteristic architecture of typical peroxiredoxin oligomers.

We next asked whether the pfuPrxM decameric ring remained intact at sub-micromolar protein concentrations, such concentrations being of interest for enzymes. First, isothermal titration calorimetry (ITC) showed no strong evidence of dissociation of pfuPrxM upon dilution (Figure 1E). By contrast, the well-characterized yeast peroxiredoxin his-Tsa1, with a critical transition concentration of 2.8 µM, is considerably more prone to dissociation, rendering it less suitable for use in scaffold-based applications. Secondly, mass photometry performed at a decamer concentration of 50 nM revealed a major species at 272 ± 8 kDa (Figure 1F), indicating that the assembly is stable even at low concentrations.

Finally, thermal stability, assessed by differential scanning calorimetry (DSC) measured at a monomer concentration of 35 µM, revealed a biphasic unfolding profile (Figure 1G). Similar to the two distinct melting transitions reported for Tsa1 by thermal shift assays (39 and 71 °C), [20] we interpreted the two transitions as corresponding to the decamer dissociation into dimers at 97 °C, followed by a total unfolding of the monomers at 109 °C.

Together, these findings establish pfuPrxM as a self-assembling decameric ring that remains intact at low concentrations and high temperatures. This stability prompted us to investigate its potential as a scaffold for enzyme immobilization.

### *Enzymatic scaffolding around the pfuPrxM ring.*

To challenge the scaffolding abilities of pfuPrxM, we placed a carbonic anhydrase (CA) from *Bos taurus* (UniProt P00921) at the C-terminus of the pfuPrxM monomer. To achieve this, we fused the two protein sequences by spacing them with a flexible poly-glycine linker consisting in five repeats of the GGGGS sequence (Figure S1). Carbonic anhydrases are a family of zinc-containing metalloenzymes that catalyze the reversible hydration of carbon dioxide into bicarbonate and protons, making them key tools in carbon capture, wastewater treatment, and gas purification processes. Additionally, their role in environmentally friendly biocatalysis supports sustainable production of chemicals and biofuels while minimizing energy consumption and waste [21].

After purification of the His-tagged CA and pfuPrxM-CA fusion proteins from bacterial expression cultures, we observed that the production protocol yielded highly pure protein samples. No significant degradation of the single-chain his-pfuPrxM-CA construct was detected (Figure 2A). Combined with DLS measurements showing a hydrodynamic diameter of 22.3 ± 7.9 nm, approximately twice that measured for the free scaffold, these results suggest that decameric rings of his-pfuPrxM bearing covalently linked CA molecules are formed in solution. Interestingly, under identical production and purification conditions, the purification yield was higher for the scaffolded enzyme than for the free enzyme. To demonstrate this, two independent production runs, performed one week apart, were carried out for his-pfuPrxM and his-CA. The first production batch of the scaffolded and non-scaffolded enzymes was purified independently of the second batch. Under these conditions, one liter of culture yielded to 1.2 and 0.8 µmol of his-pfuPrxM-CA vs. 0.8 and 0.5 µmol of his-CA (considering the monomeric form, Figure S1). This corresponds to a mean increase of 55% in molar yield for the scaffolded enzyme (Figure 2B).

Then, we assessed the enzymatic performance using a phenol red assay, which enables real-time monitoring of $CO_2$ hydration through pH-induced color changes (Figure 2C) [22]. In presence of his-pfuPrxM-CA, the time required to catalyze the reaction is shorter than in presence of his-CA, allowing to measure enzymatic reaction rate and activity. Using distinct protein monomer concentrations, we first observed that doubling the protein concentration resulted in a two-fold increase in the reaction rate, demonstrating a linear relationship between the two parameters (Figure S2). Second, we also verified that the his-pfuPrxM alone was not able to transform $CO_2$ by itself (Figure S2). Very interestingly, normalized activities (see Methods) revealed that the scaffolded CA exhibits higher activity than the non-scaffolded enzyme, corresponding to a two-fold increase (his-CA activity: 266 ± 11 WAU/mmol of monomer vs. his-pfuPrxM-CA activity: 567 ± 37 WAU/mmol of monomer).

### *Modular assembly of the pfuPrxM ring.*

Although pfuPrxM is stable at high temperatures and low concentrations, we sought to demonstrate its potential versatility as a protein scaffolding platform capable of displaying diverse, ectopic protein sequences on the same ring. To this end, we employed a co-expression strategy in *E. coli*, co-transforming bacterial cells with two plasmids: one encoding untagged pfuPrxM, and the other encoding pfuPrxM fused at its N-terminus to the $CRD_{SAT}$ tag (Figure S1). $CRD_{SAT}$ is a 19 kDa protein tag based on the carbohydrate recognition domain of human galectin-3 [23]. It binds specifically to Lactose-Sepharose, enabling straightforward purification of passenger proteins. Elution is achieved using D-lactose, an inexpensive and non-toxic ligand. In this setup, the $CRD_{SAT}$ domain functions as a model protein module and mimics the incorporation of an active domain onto the pfuPrxM scaffold.

We demonstrate that, under our co-expression conditions, untagged pfuPrxM co-elutes with $CRD_{SAT}$-tagged pfuPrxM following binding and washing on Lactose-Sepharose resin (Figure 3A), indicating assembly into hetero-oligomeric complexes. DLS analysis revealed a single peak with a hydrodynamic diameter of 23.2 ± 10.9 nm, consistent with the formation of an enlarged decameric ring (Figure 3B). Notably, this size is larger than that observed for His-tagged pfuPrxM alone, as expected from the additional sequence contributed by the $CRD_{SAT}$ tag. Moreover, with a polydispersity index of 27.5 %, the peak appears broader, suggesting the presence in solution of heterogeneous species within the assembly. This observation supports the hypothesis that hetero-decameric rings could be formed stochastically in *E. coli*, with a near-Gaussian distribution of the various possible subunit combinations.

Assuming an assembly process based on basic combinatorial principles, the majority of assembled rings are expected to contain a mixture of tagged and untagged pfuPrxM subunits. The latter expectation is supported by similar band intensities observed on the polyacrylamide gels (Fig 3A).

### *A heat-induced disulfide bridge enhances the stability of the pfuPrxM decameric ring.*

We previously showed that pfuPrxM assembles into a stable decameric ring that only begins to dissociate at elevated temperatures, consistent with its origin from a thermophilic archaeon. To further improve the structural integrity of this ring, we explored a rational engineering strategy aimed at reinforcing inter-subunit interactions.

The pfuPrxM decamer was modeled using the AlphaFold3 web server with its default settings, by submitting ten copies of the monomeric sequence in a single prediction run. Given its high accuracy in predicting both monomeric protein structures and intersubunit interfaces, particularly for conserved proteins, we considered AlphaFold3 a highly reliable tool for modeling the pfuPrxM decamer [24]. The resulting model revealed a canonical Prx decamer, approximately 13 nm in diameter, in which two monomers assemble head-to-tail into a dimer, and five dimers further organize into a pentagonal ring (Figure 4A). This architecture aligns well with our experimental data.

Structural inspection highlighted Serine 77, located on an α-helix at interface A between adjacent dimers (Figure 4A), as a potential target for stabilization. We hypothesized that substituting this residue with a cysteine (S77C) could enable the formation of inter-dimer disulfide bridges, thereby enhancing ring stability via covalent linkage. We expressed and purified the S77C variant (hereafter referred to as $pfuPrxM_{S77C}$, Figure S1) with yields comparable to pfuPrxM. Biophysical characterization by gel filtration, DLS, and cryo-EM confirmed that $pfuPrxM_{S77C}$ also forms a decameric, pentagon-shaped ring (Figure S3). Structural modeling using AlphaFold3 produced a near-identical decameric assembly (RMSD of 0.18 Å for Cα atoms). Notably, the predicted structure shows each Cys77 residue engaged in a disulfide bond with its counterpart from the adjacent dimer (Figure 4B).

DSC analysis of $pfuPrxM_{S77C}$ revealed a single thermal transition with an elevated midpoint denaturation temperature (Tm) of 112 °C (versus 97 °C and 109 °C for pfuPrxM (Figure 4C). Based on the hypothesis that the lowest temperature transition in pfuPrxM reflects decamer dissociation into dimers, the absence of this peak in $pfuPrxM_{S77C}$ suggests that its interface A is stabilized, and supports the hypothesis that the engineered cysteines form inter-dimer disulfide bridges. The higher temperature transition of 112 °C would thus reflect the global thermal denaturation of the decamer. Overall, these results indicate increased thermostability relative to pfuPrxM. To directly assess disulfide bond formation, we performed reverse-phase chromatography coupled to mass spectrometry (LC-MS) under denaturing conditions on $pfuPrxM_{S77C}$ purified and stored at 4 °C. Surprisingly, we detected only one monomeric species, suggesting that Cys77 residue was under the reduced state under these conditions (Figure 4D). This was unexpected, given the observed increase in thermostability, which we hypothesized to result from disulfide bond formation. Alternative explanations such as major entropy changes were unlikely, as the S77C substitution differs by only one atom.

We thus considered that disulfide formation might be temperature-dependent, potentially occurring during the heating step of DSC (spreading from 20 °C to 120 °C). Temperature would favor oxidation of one Cys and subsequent disulfide formation. To test this hypothesis, we pre-incubated $pfuPrxM_{S77C}$ to 90 °C (using the temperature ramp of our DSC apparatus) prior to LC-MS analysis, and observed two distinct species: one corresponding to the monomer and another consistent with a covalently linked dimer (Figure 4D). Even if the experimental mass of $54645.20 \pm 0.96$ Da is close from the theorical mass of a covalently linked dimer (54644.80 Da), to further validate the presence of disulfide bond, we performed SDS-PAGE analysis on samples pre-incubated at 90 °C, in the presence or absence of the reducing agent TCEP (Tris(2-carboxyethyl)phosphine hydrochloride) (Figure 4E). Interestingly, a basal level of TCEP-insensitive dimers is detected in both pfuPrxM and its S77C variant. They correspond to non-covalent dimers formed by head-to-tail monomer interactions, since pfuPrxM does not contain cysteines. In contrast, the disulfide-bridged dimer, partially reducible by TCEP, exhibits a slightly but consistently distinct migration pattern on SDS-PAGE, allowing its separation and identification. The abundance of this dimeric species was markedly reduced upon TCEP treatment, confirming the redox-sensitive nature of the linkage (Figure 4E) and the attribution of the lower thermal transition in the DSC experiment to the dissociation of the decamer into dimers.

Together, these results demonstrate that $pfuPrxM_{S77C}$ forms an inter-dimeric disulfide bridge upon heat activation, which contributes to its enhanced thermal stability. Interestingly, the formation of disulfide-linked dimers was not complete, suggesting that the bridging process is partial or context-dependent.

## DISCUSSION

The present work establishes the catalytically inactive peroxiredoxin mutant from *Pyrococcus furiosus* as a robust, self-assembling decameric scaffold with remarkable thermostability and oligomeric persistence at nanomolar concentrations. These properties derive from the extremophilic origin of the protein and underscore the potential of archaeal proteins as scaffolding platforms in biotechnological and synthetic biology applications. The ring-shaped decamer, retained even after complete cysteine-to-serine mutagenesis, enzymatic protein support and coexpression, exemplifies the structural resilience achievable through natural evolutionary optimization for survival under extreme conditions.

Our rational engineering strategy further demonstrates that scaffold stability can be enhanced by exploiting inter-subunit interactions. The S77C mutant of pfuPrxM introduces inter-dimer disulfide bridges that stabilize the decameric assembly at high temperatures. Although disulfide bond formation appears to be thermally induced and only partially complete, it prevents decamer dissociation and leads to an elevated thermal denaturation midpoint, highlighting the potential of covalent ring "stapling" strategies. Interestingly, human and rat Prx1 both natively contain a cysteine residue at position 83, which corresponds to position 77 in pfuPrxM. Even if no experimental structure is available for the human protein, it was demonstrated that Cys83-Cys83 disulfide bonds exist at all dimer-dimer interfaces [25]. In contrast, the X-ray structure unexpectedly reveals only one of the five possible inter-dimeric disulfide (S–S) bonds [26]. Our findings echo these previous works, yet our approach extends this concept into the hyperthermophilic regime, in which the stapling appears also partial. Besides, the results provide an avenue for designing environmentally responsive scaffolds whose stability can be modulated by temperature or alternative redox conditions.

More broadly, Prx decamers represent a promising class of protein rings for multivalent display and spatial organization of enzymatic or binding modules. Several peroxiredoxins from other Archaea (e.g., *Sulfolobus tokodaii*, *Methanocaldococcus jannaschii*) and hyperthermophilic bacteria (*Thermus thermophilus*, *Aquifex aeolicus*) also form stable oligomers with similar architectures. Systematic exploration of these homologs, particularly with mutations that abrogate catalysis, could yield a diverse toolkit of scaffolds with tunable charge distributions, surface chemistries and pH or solvent resistance. The isoelectric point (pI), surface hydrophobicity, and solubility of Prx family members vary widely across species, potentially allowing for context-specific scaffold selection based on desired physicochemical properties.

The pfuPrxM-CA chimera illustrates a key application of these scaffolds: enhancing enzymatic performance. The increased activity observed for the scaffolded carbonic anhydrase over its non-scaffolded counterpart suggests that spatial clustering on the ring surface could improve substrate turnover or improve the enzyme’s stability, thereby enhancing its catalytic activity. This could result from reduced diffusion limitations or protection from aggregation. Such phenomena, including substrate channeling, have been extensively studied in natural multi-enzyme complexes, such as the bacterial cellulosome or pyruvate dehydrogenase complex, and could now be emulated through rational protein ring design [27,6,7,28]. Moreover, the fusion strategy used to graft the functional domains could benefit from matching the hydrophilic or hydrophobic nature of the domain to that of the scaffold, optimizing orientation and stability. To expand grafting possibilities, systems such as SpyTag-SpyCatcher and SnoopTag-SnoopCatcher offer promising options for covalently attaching separately produced proteins to the ring, thereby enhancing the modularity and versatility of the Prx-based scaffold [29,30].

Another notable observation was the improvement in purification yield obtained under identical production and purification conditions. Although the yields achieved for pfuPrxM alone were not matched (~ 3.6 µmol of monomer per liter of culture), carbonic anhydrase recovered as part of the pfuPrxM scaffold exhibited a substantially higher yield (~ 1.0 µmol of monomer per liter of culture) than the enzyme expressed on its own (~ 0.65 µmol of monomer per liter of culture). This observation suggests that assembly within the pfuPrxM decamer may favor the accumulation of soluble carbonic anhydrase and points to a beneficial carry-over effect of the pfuPrxM scaffold on the fused enzyme.

Looking forward, further optimization of these scaffolds could involve ring asymmetry. As previously proposed for yeast Prx,[20] we demonstrated the versatility of the Prx by incorporating both inert (meaning his-tagged) and functional (meaning CRD-tagged) monomers in the same ring. Thus, by extension, it appears feasible to mix two or more distinct functional domains using a co-expression strategy. Incorporating multiple enzymatic domains on a single ring could facilitate synthetic metabolon design, with spatial control over catalytic steps in a reaction pathway and substrate channeling. This approach could be particularly valuable in biocatalysis. However, this raises questions regarding the control of the ring composition and assembly. Indeed, such strategies rely on the stochastic incorporation of different monomers within the ring structure. Additionally, the size, biophysical properties, or oligomeric state of the grafted protein may interfere with proper ring assembly, potentially resulting in incomplete, partially dissociated or malformed scaffolds (more specifically for the gene fusion strategy).

Lastly, cryo-EM and mass photometry provide valuable tools to characterize these assemblies under near-native conditions. Their integration with computational modeling (e.g., AlphaFold multimer predictions) allows for predictive scaffold design, where atomic-level modifications can be directly correlated to new biophysical behaviors. Our findings support the use of pfuPrxM and its derivatives not only as static scaffolds but as dynamic, engineerable platforms for synthetic biology applications.

## MATERIALS AND METHODS

### *Cloning and mutations*

pfuPrxM and $\text{pfuPrxM}_{\text{S77C}}$ homo-oligomers: pnEA plasmid containing pfuPrx gene, was mutated at the catalytic or non-catalytic cysteine residues (C46S, C205S and C211S) generating the inactive mutant pfuPrxM. For $\text{pfuPrxM}_{\text{S77C}}$, an additional mutagenesis was performed to exchange Serine 77 into Cysteine.

pfuPrxM and $\text{CRD}_{\text{SAT}}$-pfuPrxM hetero-oligomers: pnYK contains pfuPrxM and pCARGHO2 plasmid (Idylle Labs, France) contains $\text{CRD}_{\text{SAT}}$-pfuPrxM.

His-CA and pfuPrxM-CA homo-oligomers: pET20b plasmid, containing either his-CA or his-pfuPrxM-CA. Protein sequences are detailed in Figure S1. All DNA constructs were ordered at GenScript

### *Protein purification*

His-pfuPrxM and his-$\text{pfuPrxMS}_{\text{77C}}$ were independently expressed in *E. coli* strain C41(DE3) in auto-inducible ZYM5052 medium supplemented with ampicillin [31]. His-CA and his-pfuPrxM-CA were independently expressed in *E. coli* strain NiCo(DE3). Cells were grown overnight at 30 °C and collected by centrifugation. Cells were lysed in 20 mM Phosphate sodium buffer pH 7.4, 300 mM NaCl, 2 mM $MgSO_4$, 5 U $ml^{-1}$ Denarase, by sonication at 4 °C, and centrifuged at 35,000 g for 30 mn at 4 °C.

For his-tagged pfuPrxM, pfuPrxMS77C, CA and pfuPrxM-CA, supernatant was loaded on a Ni-Sepharose High Performance column in equilibration buffer A (20 mM Phosphate sodium buffer pH 7.4, 300 mM NaCl). Proteins were eluted using a concentration step of buffer A with 400 mM imidazole. An additional purification step was done in the desired buffer for his-pfuPrxM and his-pfuPrxM-CA, using a gel filtration Superdex 200 26/60 prep column (Cytiva, Sweden). Protein purification and purity were assessed by SDS-PAGE.

### *Mass spectrometry in native conditions (SEC-nMS)*

An Acquity UPLC H-class system (Waters, Milford, MA, U.S.A.) was hyphenated to a Synapt G2 HDMS mass spectrometer (Waters, Wilmslow, U.K.) for online native SEC-MS experiments. The column was an ACQUITY Premier Protein SEC Column 250 Å, 1.7 µm, 4.6 × 150 mm from Waters. The separation was carried out in isocratic mode with a 100 mM ammonium acetate pH 6.9 buffer as mobile phase. The Synapt G2 HDMS was operated in sensitivity mode and positive polarity with a capillary voltage of 3.0 kV. The sample cone voltage and pressure in the interface region were set to 120 V and 6 mbar, respectively. Data were acquired in the m/z range 1000−16000 with a 1.5 s scan time. MS data interpretation was conducted on MassLynx v4.1 (Waters, Manchester, U.K.).

Prior to SEC-nMS experiments, his-pfuPrxM was desalted in 50 mM ammonium acetate buffer pH 6.8 using Amicon Ultra Centrifugal Filter (10 kDa MWCO ; Millipore), then diluted to 10 µM (in decamer) with 100 mM ammonium acetate buffer pH 6.9.

### *Mass spectrometry in denaturing conditions (RP-MS)*

An Acquity UPLC system (Waters, Milford, MA, U.S.A.) was hyphenated to a Xevo G2-XS mass spectrometer (Waters, Wilmslow, U.K.) for online denaturing RP-MS experiments. The reverse phase column was an ACQUITY Premier Protein BEH C4 Column 300 Å, 1.7 µm, 2.1 × 100 mm from Waters. The separation was carried out at 0.4 mL/min with a 18 min gradient from 5% to 65% B in 10 min, then 80% B in 1.5 min (solvent A (water/formic acid 0.1%) and solvent B (acetonitrile/formic acid 0.1%)). The Xevo G2-XS was operated in positive polarity. Data were acquired in the m/z range 500−2000 with a 0.5 s scan time. MS data interpretation was conducted on MassLynx v4.2 (Waters, Manchester, U.K.).

Prior to RP-MS experiments, his-pfuPrxM was diluted to 2 µM (decamer) in water/formic acid 1%.

### *Cryoelectromicroscopy (cryo-EM)*

Cryo-EM images were acquired at a magnification of 120,000x on a 200 kV Glacios 2 cryo-electron microscope from ThermoFischer Scientific equipped with a Ceta-D camera, using EPU and Velox software. 4 µL of pfuPrxM and $\text{pfuPrxM}_{\text{S77C}}$ proteins in 25 mM HEPES buffer pH 7.5, 150 mM NaCl were applied on previously glow discharged (Pelco EasiGlow) C-Flat Au grids 1.2/1.3 300 mesh (Electron Microscopy Sciences) at a decamer concentration of 0.3 mg/mL (10 µM). Grids were then vitrified in liquid ethane using a Vitrobot Mk IV (ThermoFischer Scientific) at 4°C and 100% humidity, with a blotting time of 0.5 second.

### *Mass photometry (MP)*

MP measurements were performed using a TwoMP instrument (Refeyn, UK) at room temperature (approximately 24 °C). Microscope coverslips were cleaned by sequential rinsing with isopropanol and ultrapure water, followed by drying under a stream of clean gas. Cleaned coverslips were assembled with silicone gaskets to create sample wells. For data acquisition, the gaskets well was filled with 18 µL of filtered buffer (25 mM HEPES buffer pH 7.5, 150 mM NaCl) to allow focusing on the glass surface. Subsequently, 2 µL of protein sample was added, yielding a final decamer concentration of 50 nM. Movies were recorded and analyzed using DiscoverMP software (Refeyn, UK). Raw contrast values were converted into molecular masses using a standard mass calibration.

### *Dynamics light scattering (DLS)*

DLS experiments were recorded at 25 °C on a Zetasizer Nano ZS (Malvern Panalytical, UK) in a low-volume quartz cell. Protein domains were concentrated in 25 mM HEPES buffer pH 7.5, 150 mM NaCl at a monomer concentration of 50 µM. Data were processed with the default parameters included in the Zetasizer software (Malvern).

### *Isothermal titration calorimetry (ITC)*

ITC experiments were carried out using a VP-ITC instrument (Malvern, UK) at a constant temperature of 20 °C. The protein, at a monomer concentration of 100 µM in 10 mM sodium phosphate buffer (pH 6.4) containing 150 mM NaCl, was incrementally injected into the sample cell containing only buffer. Dissociation profiles were analyzed using Origin software. The critical transition concentration (CTC), corresponding to the multimer dissociation constant, was estimated using a first derivative approach.

### *Differential scanning calorimetry (DSC)*

DSC measurements were performed using a MicroCal VP-DSC instrument equipped with a 0.54 mL cell, operated under a pressure of 2 atm. Protein samples were analyzed at a monomer concentration of 35 µM, in 25 mM HEPES buffer pH 7.5, 150 mM NaCl, with a temperature scan ranging from 25 °C to 125 °C at a constant rate of 1 °C/min. The midpoint of the thermal unfolding transition ($T_m$) was determined using Origin 7.0 software (Malvern). Buffer-buffer baselines were subtracted from the raw thermograms to generate the final heat capacity (ΔCp) curves as a function of temperature.

### *Colorimetric $CO_2$ Hydration Assay*

The $CO_2$ hydration assay was performed as described by Kim and Jo [22]. Briefly, Carbonic anhydrase activity was measured using a phenol red-based colorimetric assay, adapted from a modified Wilbur-Anderson method. Briefly, 600 µL of Tris buffer (20 mM, pH 8.3) containing 100 µM phenol red was mixed with 10 µL of enzyme solution resuspended in the same Tris Buffer in a cuvette maintained at 0 °C and nitrogen-flushed. The reaction was initiated by adding 400 µL of $CO_2$-saturated water, and the absorbance at 570 nm was monitored during 90 sec using a UV-Vis spectrophotometer (Agilent Cary 3000 Peltier). Enzymatic activity was determined based on the time required for the pH to decrease from 7.5 to 6.5, inferred from absorbance changes.

To ensure a reliable comparison, we expressed protein concentrations in terms of monomer equivalents for both native and scaffolded CA. Thus, for each protein concentration (1.1, 2.2, or 4.4 $nmol·L^{-1}$, expressed as monomer equivalents of his-CA or his-pfuPrxM-CA), activity was measured in Wilbur-Anderson units (WAU), as described by Kim and Joe [22]. Activity values were then normalized to the monomer concentration to allow direct comparison between native and scaffolded CA. Results are expressed as the mean ± standard deviation in WAU/mmol of monomer.

### *Hetero-oligomeric assembly of pfuPrxM*

Hetero-oligomeric pfuPrxM rings were generated by co-expression of tagged and untagged pfuPrxM subunits. Briefly, the pfuPrxM coding sequence was cloned into both the pCARGHO2 and pnYK vectors, yielding $CRD_{SAT}$-tagged and untagged versions of the protein, respectively. The pCARGHO2 and pnYK plasmids confer ampicillin and kanamycin resistance, respectively. *Escherichia coli* BL21(DE3) cells were co-transformed with both plasmids by heat shock (42 °C, 60 s) and transformants were selected on agar plates containing the appropriate antibiotics. Liquid cultures were subsequently grown in selective LB medium, and protein expression was induced with 0.2 mM IPTG (isopropyl β-D-1-thiogalactopyranoside). Cells were harvested and lysed by sonication in 25 mM HEPES, 300 mM NaCl, pH 7.4. Following clarification by centrifugation, the soluble fraction was incubated with Lactose-Sepharose resin, which specifically binds the $CRD_{SAT}$ tag. Bound proteins were eluted with lysis buffer supplemented with 200 mM D-lactose. Protein purification was monitored by SDS-PAGE.

## SUPPLEMENTARY MATERIAL DESCRIPTION

The supplementary figures S1, S2 and S3 report to the protein sequences used in this study, to the characterization of the decameric ring architecture of the $pfuPrxM_{S77C}$ variant and to the functional characterization of pfuPrxM in a carbonic anhydrase activity assay, respectively.

## CONFLICT OF INTEREST

MEC, AK, and MQ are listed as co-inventors on patent WO2022/122998, entitled 'Multimeric proteins of the peroxide reductase family as scaffold proteins'. LB is the Chief Executive Officer of Catsalyze®, which holds the rights to this patent. JC and AB are employees of Catsalyze®.

## ACKNOWLEDGEMENTS

This work was supported by the French National Center for Scientific Research (CNRS), University of Lorraine (France), SAYENS (« Société d’Accélération du Transfert de Technologies », Technology Transfer Acceleration Corporation, Dijon, France) and Catsalyze®. Access to the MS, cryo-EM, DSC, DLS and ITC core facilities of the University of Lorraine was deeply appreciated (SMP IBSLor, B2S facility). The authors thank MassLor platform for access to the denaturing mass spectrometry equipment. The authors thank The BioOrganic Mass Spectrometry laboratory (LSMBO; Institut Pluridisciplinaire Hubert Curien (IPHC); University of Strasbourg) hosting an IBiSA-certified proteomic platform, and member of the French Proteomic Infrastructure (ProFI), for access to the mass photometry and to the native mass spectrometry equipment.

## AUTHOR CONTRIBUTIONS

**Alexis Boutilliat**: conceptualization; investigation; review & editing.

**Mateo Sarica**: investigation; review & editing.

**Benoit Bragantini**: investigation; review & editing.

**Hortense Mazon**: investigation; review & editing.

**Julie Couillaud**: investigation; review & editing.

**Louis Bézert**: funding acquisition; review & editing.

**Sophie Rahuel-Clermont**: funding acquisition; review & editing.

**Marie-Eve Chagot**: conceptualization; project administration; investigation; supervision; review & editing; funding acquisition.

**Alexandre Kriznik**: conceptualization; project administration; investigation; supervision; review & editing; funding acquisition.

**Marc Quinternet**: conceptualization; project administration; investigation; supervision; review & editing; funding acquisition; writing – original draft preparation.

# FIGURES

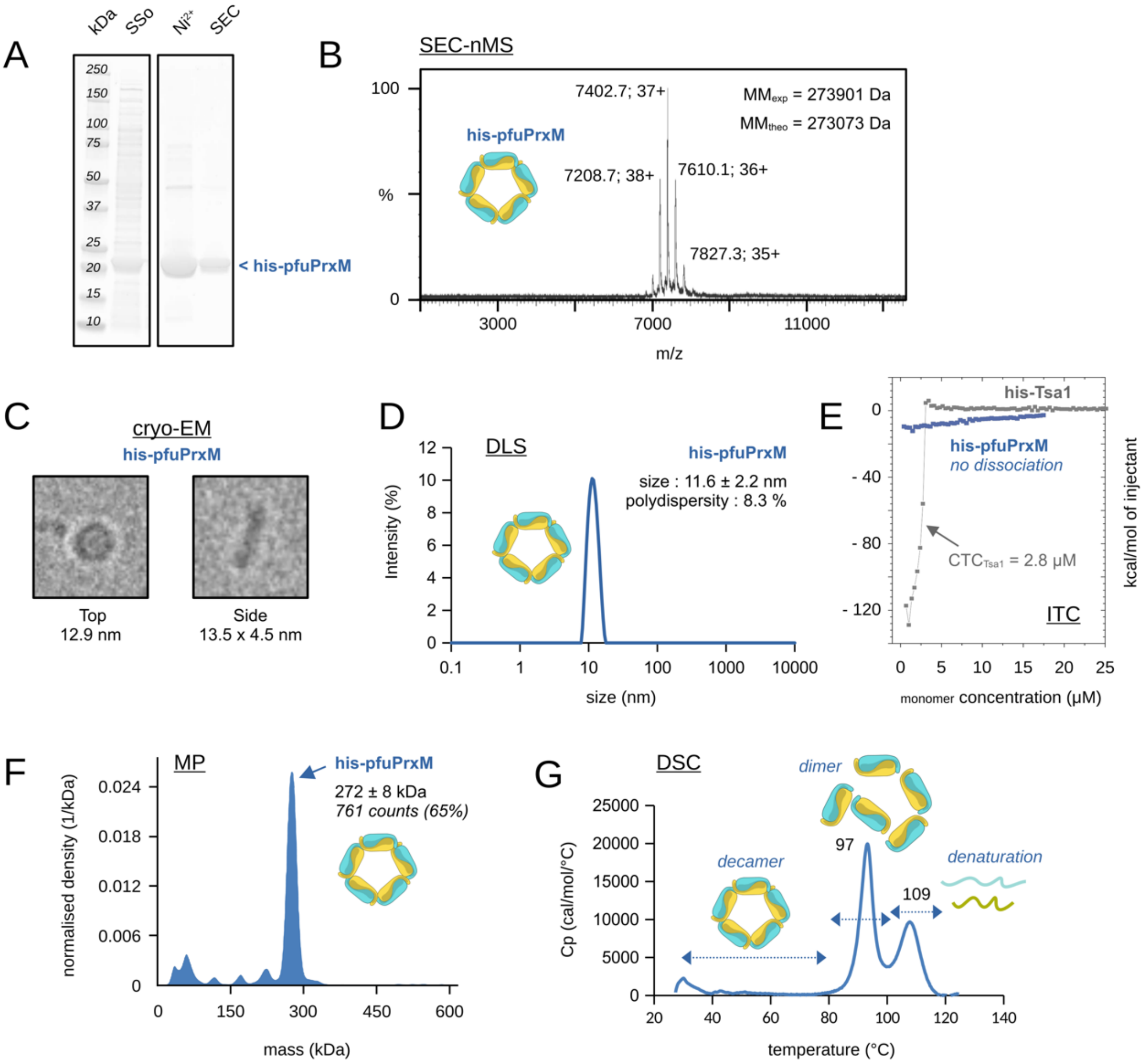

**Figure 1**. **In vitro characterization of the catalytically inactive mutant of Peroxiredoxin 1 from *Pyrococcus furiosus* (pfuPrxM).** (A) SDS-PAGE analysis of the purification process. SSO, $Ni^{2+}$, and SEC correspond to the soluble fraction after sonication, immobilized metal affinity chromatography, and size-exclusion chromatography, respectively. (B) Native mass spectrometry analysis following size-exclusion chromatography. Experimental and theoretical molecular masses are indicated. The decamer concentration was 10 µM. (C) Representative cryo-EM micrograph of pfuPrxM particles and corresponding diameter measurement. (D) Particle size distribution and polydispersity determined by dynamic light scattering (DLS). (E) Dissociation analysis monitored by isothermal titration calorimetry (ITC). The critical transition concentration (CTC) determined for Tsa1 is indicated. (F) Mass photometry analysis at a decamer concentration of 50 nM. The molecular mass and particle count corresponding to the major specie are indicated. (G) Differential scanning calorimetry (DSC) profile showing the temperatures associated with the different thermal transitions. Cp refers to the heat capacity. All experiments were performed using N-terminally his-tagged pfuPrxM.

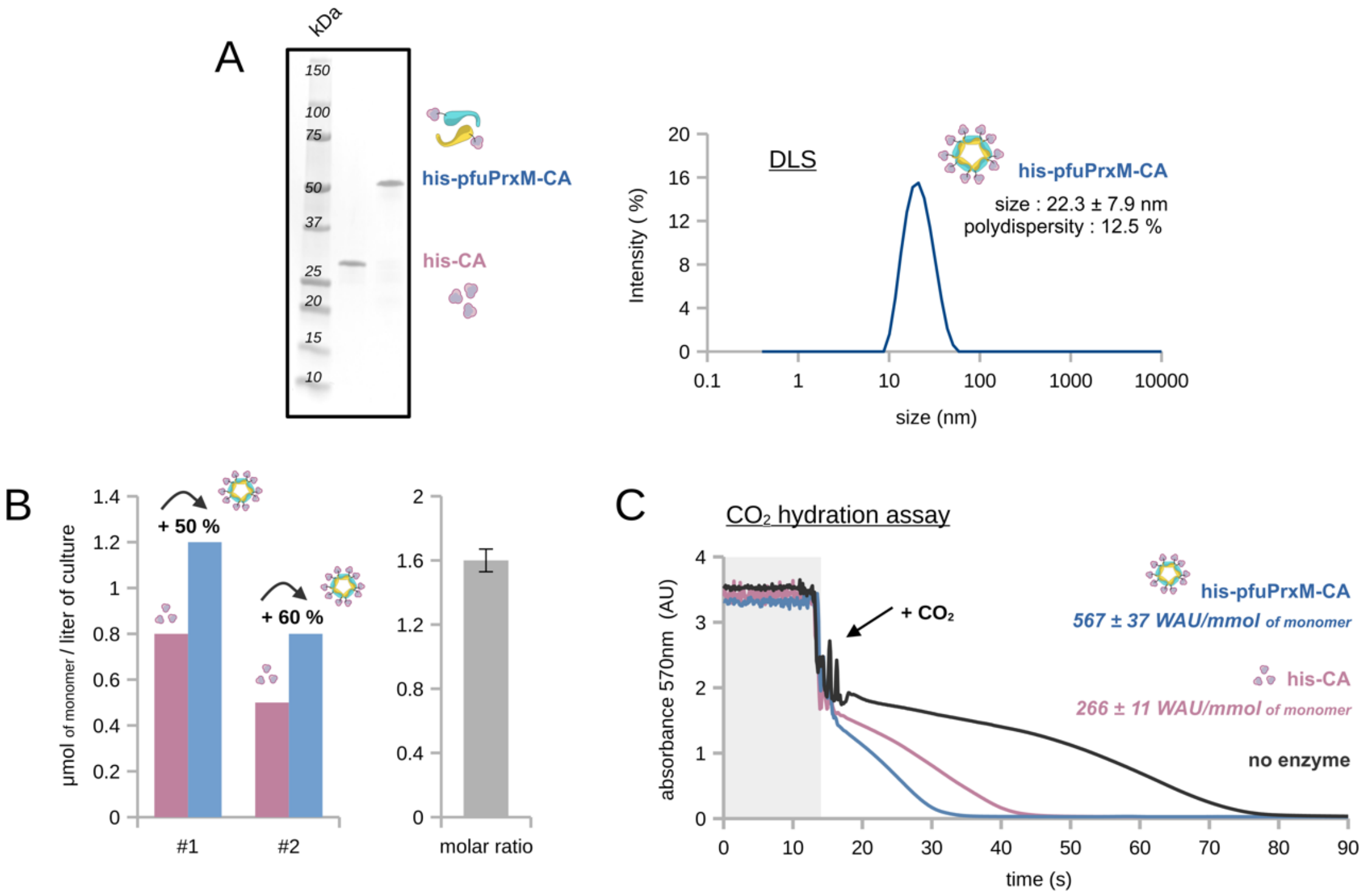

**Figure 2**. **Functional characterization of the pfuPrxM-carbonic anhydrase fusion protein (pfuPrxM-CA).** (A) SDS-PAGE analysis of purified his-tagged carbonic anhydrase (his-CA) and pfuPrxM-carbonic anhydrase fusion protein (his-pfuPrxM-CA). Particle size distribution and polydispersity determined by DLS for his-pfuPrxM-CA. (B) Purification yields (in µmol of monomer/L of bacterial culture) obtained for his-CA (in magenta) and his-pfuPrxM-CA (in blue) in two distinct cultures are presented. The mean molar ratio his-pfuPrxM-CA/his-CA is indicated on a diagram. (C) Carbonic anhydrase activity assay monitored by $CO_2$ hydration. Absorbance at 570 nm is plotted against the time, for a monomer concentration of 2.2 nM. Several protein concentrations were tested and the mean activities measured in WAU/mmol of monomer for his-CA and his-pfuPrxM-CA are indicated. The reaction performed in the absence of enzyme was used as a reference. All analyses were performed using N-terminally his-tagged proteins.

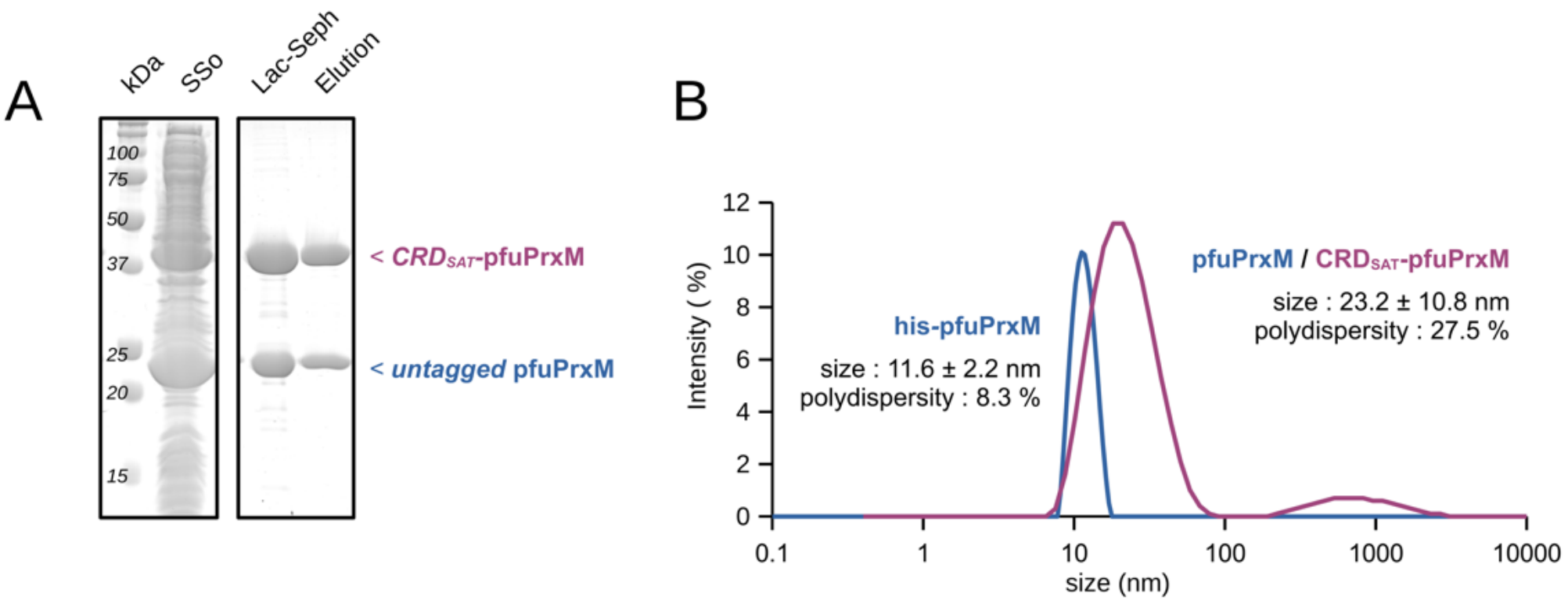

**Figure 3. Composite decameric rings obtained by protein coexpression.** (A) SDS-PAGE analysis of the purification process. SSO, Lac-Seph, and Elution correspond to the soluble fraction after sonication, Lactose-Sepharose affinity beads, and D-Lactose elution, respectively. (B) Dynamic light scattering (DLS) analysis of His-tagged pfuPrxM and composite pfuPrxM/CRD$_{SAT}$-pfuPrxM rings. The hydrodynamic diameter and the polydispersity of the particles are indicated.

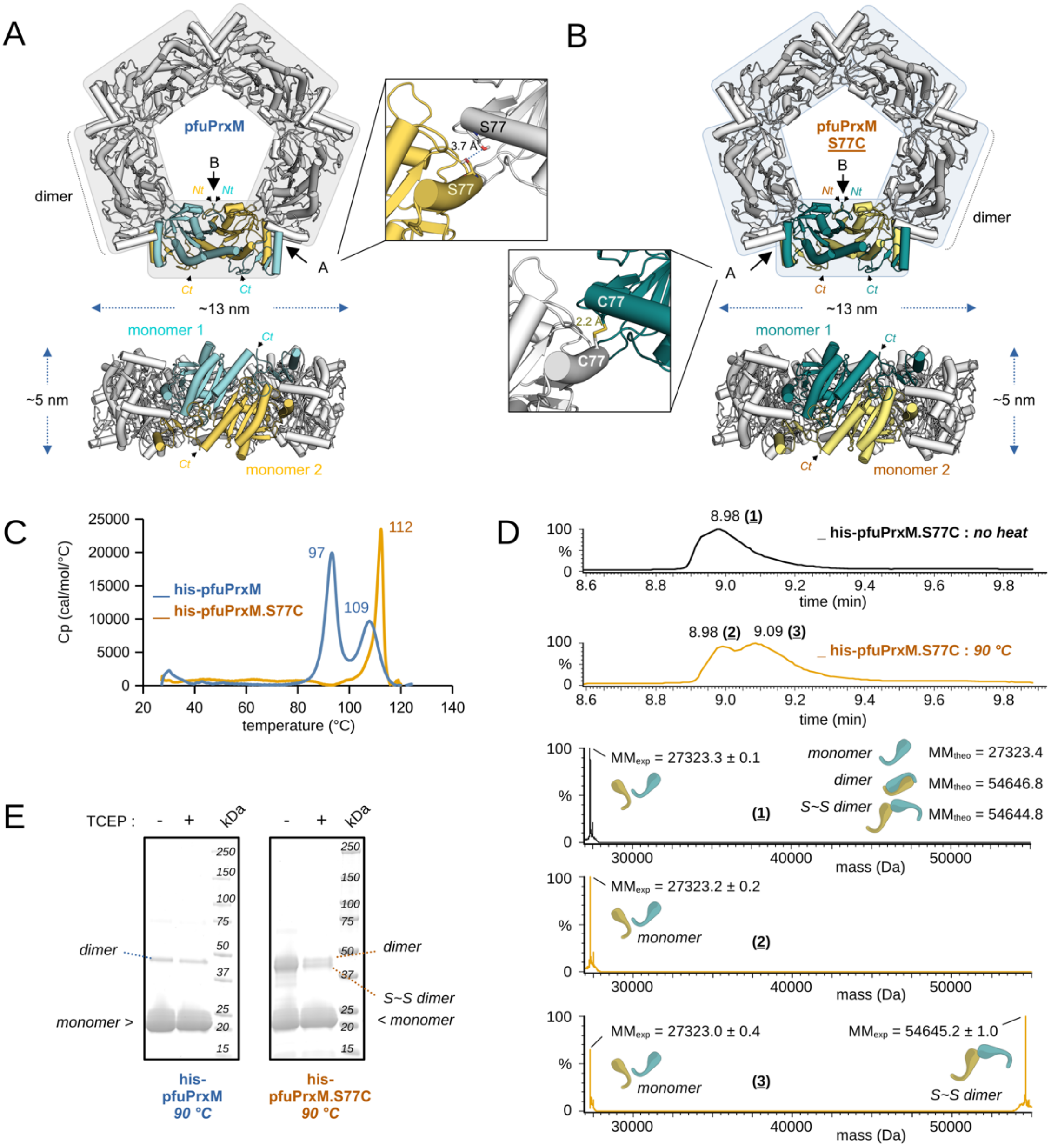

**Figure 4. In vitro characterization of the heat-induced disulfide bridge in $pfuPrxM_{S77C}$.** (A, B) AlphaFold3 modeling of pfuPrxM and $pfuPrxM_{S77C}$ decameric ring assemblies. Top and side views are shown. Each dimer is highlighted in a grey box. “B” and “A” refer to monomer-monomer and dimer-dimer interfaces, respectively. Ring dimensions are indicated. Within a single dimer, monomers 1 and 2 are shown in cyan and yellow, respectively. A close-up view of the S77/C77 region is highlighted, and O-O and S-S distances measured in the model are indicated. (C) Differential scanning calorimetry profiles comparing thermal transitions of his-pfuPrxM and $his\text{-}pfuPrxM_{S77C}$. Cp denotes heat capacity. (D) LC-MS analysis under denaturing conditions of $his\text{-}pfuPrxM_{S77C}$ before and after heating at 90 °C. Deconvoluted spectra from LC chromatogram of peaks (1), (2), and (3) are shown. Experimental ($MM_{exp}$) and theoretical ($MM_{theo}$) molecular masses corresponding to the monomer, dimer, and disulfide-bridged dimer are indicated. (E) polyacrylamide gel electrophoresis in denaturant conditions of heated his-tagged pfuPrxM and $pfuPrxM_{S77C}$ samples, with or without TCEP. The positions of the monomer, non-covalent dimer, and disulfide-linked dimer are indicated. All experiments were performed using N-terminally his-tagged proteins.

# SUPPLEMENTAL FIGURES

**>pfuPrxM** (inactive mutant of Peroxiredoxin from *Pyrococcus furiosus,* C to S substitutions are indicated)

MIVIGEKFPEVEVKTTHGVIKLPDHFTKQGKWFMLFSHPADFTPV**S**TTEFYGLQIRLEKFRELGVEPIGLSVDQV
FSHLKWMEWIKEKLGVEIEFPVIADDRGDLAEKLGMIPSGSTITARAVFIVDDKGIIRAIVYYPAEVGRDWDEIL
RLVKALKISTEKGVALPHKWPNNELIGDKVIVPPASSVEQIKEREEAKAKGEIE**S**YDWWF**S**YKKLE

**>his-pfuPrxM** (N-terminal his-tagged pfuPrxM, with a 3C cleavage site)

*6xHis* *3C site* *pfuPrxM*
MGSS**HHHHHH**SSGTGSG**LEVLFQGP**HMIVIGEKFPEVEVKTTHGVIKLPDHFTKQGKWFMLFSHPADFTPV**S**TTE
FYGLQIRLEKFRELGVEPIGLSVDQVFSHLKWMEWIKEKLGVEIEFPVIADDRGDLAEKLGMIPSGSTITARAVF
IVDDKGIIRAIVYYPAEVGRDWDEILRLVKALKISTEKGVALPHKWPNNELIGDKVIVPPASSVEQIKEREEAKA
KGEIE**S**YDWWF**S**YKKLE

**>his-CA** (N-terminal his-tagged carbonic anhydrase from Bos taurus, no cleavage site)

*6xHis* *3C site* *Carbonic anhydrase*
MGSS**HHHHHH**SSGTGSG**LEVLFQGP**HMSHHWGYGKHNGPEHWHKDFPIANGERQSPVDIDTKAVVQDPALKPLAL
VYGEATSRRMVNNGHSFNVEYDDSQDKAVLKDGPLTGTYRLVQFHFHWGSSDDQGSEHTVDRKKYAAELHLVHWN
TKYGDFGTAAQQPDGLAVVGVFLKVGDANPALQKVLDALDSIKTKGKSTDFPNFDPGSLLPNVLDYWTYPGSLTT
PPLLESVTWIVLKEPISVSSQQMLKFRTLNFNAEGEPELLMLANWRPAQPLKNRQVRGFPK

**>his-pfuPrxM-CA** (N-terminal his-tagged pfuPrxM fused with a polyglycine linker and CA)

*6xHis* *3C site* *pfuPrxM*
MGSS**HHHHHH**SSGTGSG**LEVLFQGP**HMIVIGEKFPEVEVKTTHGVIKLPDHFTKQGKWFMLFSHPADFTPV**S**TTE
FYGLQIRLEKFRELGVEPIGLSVDQVFSHLKWMEWIKEKLGVEIEFPVIADDRGDLAEKLGMIPSGSTITARAVF
IVDDKGIIRAIVYYPAEVGRDWDEILRLVKALKISTEKGVALPHKWPNNELIGDKVIVPPASSVEQIKEREEAKA
*polyglycine linker* *Carbonic anhydrase*
KGEIE**S**YDWWF**S**YKKLE**GGGGSGGGGSGGGGSGGGGSGGGGS**MSHHWGYGKHNGPEHWHKDFPIANGERQSPVDI
DTKAVVQDPALKPLALVYGEATSRRMVNNGHSFNVEYDDSQDKAVLKDGPLTGTYRLVQFHFHWGSSDDQGSEHT
VDRKKYAAELHLVHWNTKYGDFGTAAQQPDGLAVVGVFLKVGDANPALQKVLDALDSIKTKGKSTDFPNFDPGSL
LPNVLDYWTYPGSLTTPPLLESVTWIVLKEPISVSSQQMLKFRTLNFNAEGEPELLMLANWRPAQPLKNRQVRGF
PK

**>$CRD_{SAT}$-pfuPrxM** (N-terminal $CRD_{SAT}$-tagged pfuPrxM, with a TEV cleavage site)

$CRD_{SAT}$
MSATGAYPATGPYGAPAGPLIVPYNLPLPGGVVPKMLITILGTVKPNANRIALDFQRGNDVAFHFNPRFNENNRR
VIVCNTKLDNNWGREERQSVFPFESGKPFKIQVLVEPDHFKVAVNDAHLLQYNHRVKKLNEISKLGISGDIDLTS
*TEV site* *pfuPrxM*
TSYTMISSGVDLGT**ENLYFQS**HMIVIGEKFPEVEVKTTHGVIKLPDHFTKQGKWFMLFSHPADFTPV**S**TTEFYGL
QIRLEKFRELGVEPIGLSVDQVFSHLKWMEWIKEKLGVEIEFPVIADDRGDLAEKLGMIPSGSTITARAVFIVDD
KGIIRAIVYYPAEVGRDWDEILRLVKALKISTEKGVALPHKWPNNELIGDKVIVPPASSVEQIKEREEAKAKGEI
E**S**YDWWF**S**YKKLE

**>his-$pfuPrxM_{S77C}$** (S77C variant of his-pfuPrxM)

*6xHis* *3C site* $pfuPrxM_{S77C}$
MGSS**HHHHHH**SSGTGSG**LEVLFQGP**HMIVIGEKFPEVEVKTTHGVIKLPDHFTKQGKWFMLFSHPADFTPV**S**TTE
FYGLQIRLEKFRELGVEPIGLSVDQVF**C**HLKWMEWIKEKLGVEIEFPVIADDRGDLAEKLGMIPSGSTITARAVF
IVDDKGIIRAIVYYPAEVGRDWDEILRLVKALKISTEKGVALPHKWPNNELIGDKVIVPPASSVEQIKEREEAKA
KGEIE**S**YDWWF**S**YKKLE

**Supplementary figure S1. Protein and signature sequences used in this study.**

Peculiar features are highlighted and annotated.

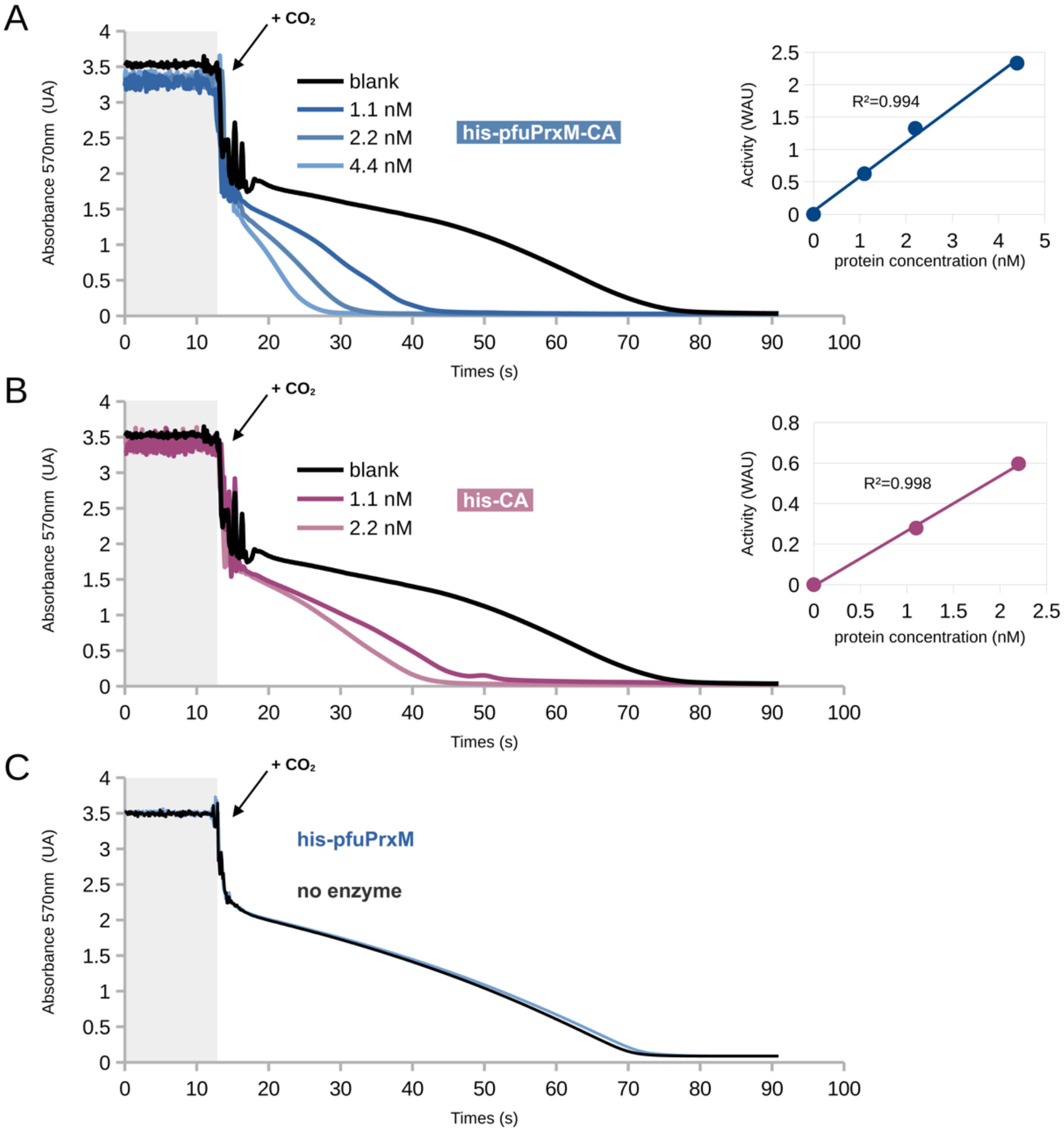

**Supplementary figure S2. Functional characterization of pfuPrxM in a carbonic anhydrase activity assay.** (A, B) Absorbance at 570 nm is plotted against the reaction time, for a different protein concentration (considering the monomer). The derived activity in WAU (Wilbur-Anderson Units) calculated as described in Kim et al., (Catalysts, 2022) is plotted against the protein concentration, demonstrating a linear relationship between the two parameters (see $R^2$ values). (C) Control experiment. The decrease in absorbance at 570 nm was similar in the presence and absence of his-pfuPrxM, indicating that the pfuPrxM scaffold does not significantly catalyze $CO_2$ hydration by itself under the conditions tested. The experiment was performed using a protein concentrated at 2.2 nm (considering the monomer).

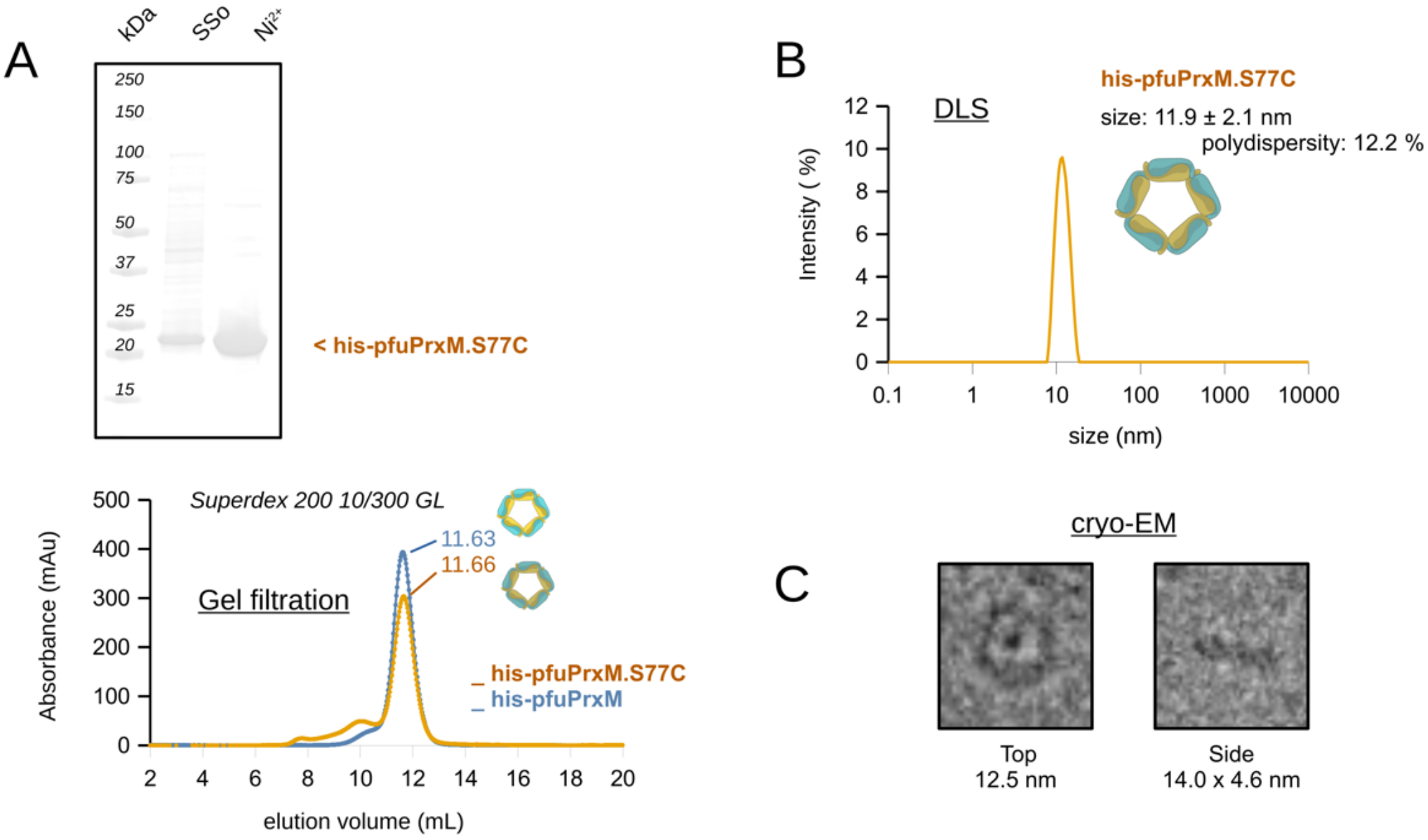

**Supplementary figure S3. In vitro characterization of the decameric ring architecture of the pfuPrxM S77C variant.** (A) SDS-PAGE analysis of the purification procedure. SSo and $Ni^{2+}$ correspond to the soluble fraction obtained after sonication and immobilized metal affinity chromatography, respectively. Size-exclusion chromatography profiles of his-tagged pfuPrxM and $pfuPrxM_{S77C}$ obtained on a Superdex 200 column are compared. The highly similar elution volumes indicate that both proteins adopt comparable quaternary architectures. (B) Particle size distributions determined by dynamic light scattering (DLS). Hydrodynamic diameters and polydispersity indices are indicated. The values obtained for his-$pfuPrxM_{S77C}$ are highly similar to those measured for his-pfuPrxM. (C) Representative cryo-EM micrographs of $pfuPrxM_{S77C}$ particles and corresponding particle diameter measurements. The measured dimensions are consistent with those previously determined for pfuPrxM. All experiments were performed using N-terminally his-tagged proteins.

# REFERENCES

1. Axén, R., Porath, J. & Ernback, S. Chemical coupling of peptides and proteins to polysaccharides by means of cyanogen halides. *Nature* **214**, 1302–1304 (1967).
2. Sheldon, R. A. Enzyme immobilization: The quest for optimum performance. *Adv. Synth. Catal.* **349**, 1289–1307 (2007).
3. Rodrigues, R. C., Ortiz, C., Berenguer-Murcia, Á., Torres, R. & Fernández-Lafuente, R. Modifying enzyme activity and selectivity by immobilization. *Chem Soc Rev* **42**, 6290–6307 (2013).
4. Fahim, Y. A., Ragab, W. M., Hasani, I. W. & El-Khawaga, A. M. Biomedical and environmental applications via nanobiocatalysts and enzyme immobilization. *Eur. J. Med. Res.* **30**, 505 (2025).
5. Conrado, R. J., Varner, J. D. & DeLisa, M. P. Engineering the spatial organization of metabolic enzymes: mimicking nature’s synergy. *Curr. Opin. Biotechnol.* **19**, 492–499 (2008).
6. Bayer, E. A., Belaich, J.-P., Shoham, Y. & Lamed, R. The Cellulosomes: Multienzyme Machines for Degradation of Plant Cell Wall Polysaccharides. *Annu. Rev. Microbiol.* **58**, 521–554 (2004).
7. Dueber, J. E. *et al.* Synthetic protein scaffolds provide modular control over metabolic flux. *Nat. Biotechnol.* **27**, 753–759 (2009).
8. Zhu, J. *et al.* Protein Assembly by Design. *Chem. Rev.* **121**, 13701–13796 (2021).
9. Gad, S. & Ayakar, S. Protein scaffolds: A tool for multi-enzyme assembly. *Biotechnol. Rep.* **32**, e00670 (2021).
10. Ledesma-Fernandez, A. *et al.* Engineering bio-brick protein scaffolds for organizing enzyme assemblies. *Protein Sci.* **33**, e4984 (2024).
11. Rhee, S. G., Woo, H. A., Kil, I. S. & Bae, S. H. Peroxiredoxin functions as a peroxidase and a regulator and sensor of local peroxides. *J. Biol. Chem.* **280**, 50501–50504 (2005).
12. Wood, Z. A., Schröder, E., Harris, J. R. & Poole, L. B. Structure, mechanism and regulation of peroxiredoxins. *Trends Biochem. Sci.* **28**, 32–40 (2003).
13. Liebthal, M. F., Maynard, D. & Dietz, K. J. Peroxiredoxins and redox signaling in plants. *Antioxid. Redox Signal.* **28**, 609–624 (2018).
14. Day, A. M. *et al.* Inactivation of a Peroxiredoxin by Hydrogen Peroxide Is Critical for Thioredoxin-Mediated Repair of Oxidized Proteins and Cell Survival. *Mol. Cell* **45**, 398–408 (2012).
15. Rhee, S. G. & Kil, I. S. Multiple Functions and Regulation of Mammalian Peroxiredoxins. *Annu. Rev. Biochem.* **86**, 749–775 (2017).

16. Nelson, K. J. *et al.* Analysis of the peroxiredoxin family: using active-site structure and sequence information for global classification and residue analysis. *Proteins Struct. Funct. Bioinforma.* **79**, 947–964 (2011).
17. Hall, A., Karplus, P. A. & Poole, L. B. Typical 2-Cys peroxiredoxins—structures, mechanisms and functions. *FEBS J.* **276**, 2469–2477 (2009).
18. Parsonage, D. *et al.* Analysis of the link between enzymatic activity and oligomeric state in AhpC, a bacterial peroxiredoxin. *Biochemistry* **44**, 10583–10592 (2005).
19. Sarma, G. N. *et al.* Glutaredoxin domain of the Plasmodium falciparum thioredoxin-like protein 1 (PfTrxL1) and peroxiredoxin complex structure and its redox-dependent interaction with thioredoxin. *J. Mol. Biol.* **346**, 1021–1034 (2005).
20. Zimmermann, J. *et al.* Hetero-oligomerization drives structural plasticity of eukaryotic peroxiredoxins. *Nat. Chem. Biol.* **22**, 580–592 (2026).
21. González, J. M. & Fisher, S. Z. Carbonic Anhydrases in Industrial Applications. in *Carbonic Anhydrase: Mechanism, Regulation, Links to Disease, and Industrial Applications* (eds Frost, S. C. & McKenna, R.) vol. 75 405–426 (Springer Netherlands, Dordrecht, 2014).
22. Kim, J. H. & Jo, B. H. A Colorimetric CO2 Hydration Assay for Facile, Accurate, and Precise Determination of Carbonic Anhydrase Activity. *Catalysts* **12**, 1391 (2022).
23. Kriznik, A. *et al.* $CRD_{SAT}$ Generated by pCARGHO: A New Efficient Lectin-Based Affinity Tag Method for Safe, Simple, and Low-Cost Protein Purification. *Biotechnol. J.* **14**, 1800214 (2019).
24. Abramson, J. *et al.* Accurate structure prediction of biomolecular interactions with AlphaFold 3. *Nature* **630**, 493–500 (2024).
25. Lee, W. *et al.* Human Peroxiredoxin 1 and 2 Are Not Duplicate Proteins. *J. Biol. Chem.* **282**, 22011–22022 (2007).
26. Matsumura, T. *et al.* Dimer-Oligomer Interconversion of Wild-type and Mutant Rat 2-Cys Peroxiredoxin. *J. Biol. Chem.* **283**, 284–293 (2008).
27. Perham, R. N. Swinging Arms and Swinging Domains in Multifunctional Enzymes: Catalytic Machines for Multistep Reactions. *Annu. Rev. Biochem.* **69**, 961–1004 (2000).
28. Wheeldon, I. *et al.* Substrate channelling as an approach to cascade reactions. *Nat. Chem.* **8**, 299–309 (2016).

29. Zakeri, B. *et al.* Peptide tag forming a rapid covalent bond to a protein, through engineering a bacterial adhesin. *Proc. Natl. Acad. Sci.* **109**, (2012).

30. Veggiani, G. *et al.* Programmable polyproteams built using twin peptide superglues. *Proc. Natl. Acad. Sci.* **113**, 1202–1207 (2016).

31. Studier, F. W. Protein production by auto-induction in high-density shaking cultures. *Protein Expr. Purif.* **41**, 207–234 (2005).